\documentclass[12pt]{article}

\usepackage{graphics, amsmath, amssymb, graphicx}
\usepackage{setspace, natbib}
\usepackage{caption, tabularx}
\usepackage{url}
\usepackage{mathptmx}
\usepackage{booktabs}
\usepackage{hyperref}
\usepackage{pdflscape}
\usepackage[left=1in,right=1in,top=1in, bottom=1in]{geometry}

\usepackage{tikz}
\usepackage{mathpazo}
\usepackage[T1]{fontenc}
\usepackage{microtype}
\usepackage{caption}
\usetikzlibrary{arrows.meta, positioning, decorations.pathreplacing, calligraphy}
 
\hypersetup{
    colorlinks=true,
    linkcolor=blue,
    citecolor=blue,
    urlcolor=blue
}

\usepackage{float}
\newfloat{exhibit}{htbp}{loe}[section]
\floatname{exhibit}{Exhibit}

\newcolumntype{Y}{>{\centering\arraybackslash}X}

\begin{document}

\begin{titlepage}
\title{\bf Lookahead Bias in Large Language Models:\\Measurement and Mitigation\thanks{\scriptsize Joseph Engelberg, William Mullins, and Luka Vulicevic are at UC San Diego. Songrun He is at the Chinese University of Hong Kong. Linying Lv and Asaf Manela are at Washington University in St. Louis. Jimmy Wu is at the University of Iowa. We thank Claude Opus 4.6 for research assistance that included reviewing the paper, copy-editing, formatting, and proofreading.}}
\author{Joseph Engelberg \quad\quad Songrun He \quad\quad Linying Lv \quad\quad Asaf Manela\\[0.5em] William Mullins \quad\quad Luka Vulicevic \quad\quad Jimmy Wu}
\date{October 2026}
\maketitle

\begin{abstract}
\noindent Large language models are increasingly central to finance research, yet their training on recent data raises lookahead bias concerns. Whether this bias materially affects a given application is an empirical question, but answering it requires benchmarks themselves free of lookahead bias. We survey two complementary strategies. The first, \textit{changing the text}, anonymizes inputs so the model cannot link them to its training data; we focus on \textit{entity neutering}, which uses the language model itself to iteratively remove identifying information. The second, \textit{changing the model}, trains models exclusively on data available before each historical period; we focus on \textit{chronologically consistent language models} for pretraining and instruction tuning. We illustrate both approaches when predicting stock returns from news and offer guidance on tool selection across research contexts.
\end{abstract}

\thispagestyle{empty}
\end{titlepage}

\newpage
\setcounter{page}{1}
\setstretch{1.5}

\section{Introduction}

Large language models have rapidly entered nearly every domain of financial research. They extract sentiment from earnings calls, classify news articles, and generate trading signals. Their ability to process unstructured text at scale has enabled research into questions once considered unquantifiable.

Yet these models harbor a subtle danger. Modern language models learn from vast text corpora that include data from recent years. When a researcher asks such a model to analyze a 2010 news article, the model may ``know'' what happened to that company in 2012. This lookahead bias --- an instance of training leakage --- can inflate the apparent predictive power of text-based strategies and undermine the validity of backtests.\footnote{A related computer-science literature studies training-data memorization and test-set contamination. \cite{carlini_extracting_2021} show that individual training examples can be extracted from language models; \cite{magar_data_2022} show empirically that models can memorize contaminated observations without using them to improve downstream performance; and \cite{carlini_quantifying_2023} show that memorization increases with model capacity, repeated exposure to an observation, and prompt context. \cite{golchin_time_2024} and \cite{oren_proving_2024} develop methods for detecting contamination without access to the model's training data, while \cite{roberts_cutoff_2024} use model training cutoffs and benchmark release dates to study contamination over time.}

The concern is not merely theoretical. Finance research depends on the principle that prices reflect information available at the time. Market efficiency tests assume traders cannot peek into the future.\footnote{Related problems arise when historical samples are constructed, or observations are selected for analysis, using information realized only subsequently. \cite{banz_sample_1986} distinguish lookahead from ex-post-selection bias in COMPUSTAT data. \cite{brown_survivorship_1992} and \cite{carhart_survivorship_2002} show how conditioning on subsequent survival can distort measured performance and predictability, while \cite{carpenter_lynch_1999} show that lookahead-biased methodologies and fund attrition can materially affect measured performance persistence. The LLM setting is analogous in that information unavailable at the historical date enters the analysis, but here that information can reside in the model's parameters rather than be introduced at the sample-construction stage.} A language model that has read tomorrow's news violates this assumption, potentially biasing measures of risk, return predictability, and market inefficiency.

A growing literature has begun to examine this problem. \citet{glasserman_assessing_2023} first documented the concern by showing that GPT-based sentiment analysis of stock news can exhibit patterns consistent with lookahead bias. \citet{sarkar_lookahead_2024} demonstrate that even after masking company names, language models can often identify firms from contextual clues, rendering simple anonymization insufficient. \citet{ludwig2025large} develop an econometric framework for understanding when and how general training leakage affects predictions. \citet{levy_caution_2024} shows that language models exhibit poor numerical reasoning but strong memorization of some historical data, raising questions about what drives their apparent forecasting ability. Relatedly, \citet{lopez-lira_memorization_2025} provide evidence that commercial language models can perfectly recall some economic and financial data from before their knowledge cutoffs, making it difficult to distinguish genuine forecasting from memorization. \citet{crane2025total} further show that LLM recall accuracy varies substantially across series and degrades as one moves further back in time, with CPI and unemployment recalled accurately but GDP and industrial production exhibiting large errors.

Whether lookahead bias materially affects a given application is an empirical question. But answering it requires a benchmark --- a set of predictions that are themselves free of lookahead bias. Constructing such a benchmark leads naturally to two strategies: \textit{changing the text} so the model cannot link it to its training data, or \textit{changing the model} to one trained only on historically available information.

This paper surveys recent advances in both strategies. For the first, we focus on \textit{entity neutering} \citep{engelberg_entity_2025}, which keeps the powerful frontier models but anonymizes the input text. The idea is simple: if the model cannot identify the firm or the time period, it cannot use information about them from its training data. By iteratively masking and paraphrasing text until the model fails to recognize the subject, researchers can reduce identification rates to random chance while preserving the text's semantic content.

For the second strategy, we focus on \textit{chronologically consistent language models}. \citet{he_chronologically_2025} develop ChronoBERT and ChronoGPT, model families spanning 1999 to 2024, each trained exclusively on data available before its knowledge cutoff. \citet{he_chronoinstruct_2025} extend this approach to instruction-tuned models, training ChronoGPT-Instruct to respond to natural language prompts without introducing lookahead bias through the fine-tuning process.

The key finding across both strategies is reassuring: in applications predicting daily stock returns from financial news, lookahead bias appears modest. Strategies based on anonymized text perform nearly as well as those using raw text. Chronologically consistent models match the performance of much larger, temporally inconsistent alternatives in embedding-based strategies and retain economically meaningful predictive power in prompt-based strategies. %

However, researchers should not assume these findings generalize to all settings. Recent work suggests lookahead bias poses greater risks in certain contexts. \citet{lopez-lira_memorization_2025} document that commercial language models can perfectly recall specific economic and financial data series, with recall stronger for recent observations and prominent firms. \citet{didisheim_ais_2025} find that lookahead bias is most pronounced at lower data frequencies and for aggregate market predictions rather than individual stocks. The reassuring findings reported here --- based on daily, stock-level news sentiment --- may not extend to applications involving monthly or quarterly forecasts, aggregate market timing, or the largest frontier models. We encourage researchers to apply the tools surveyed here to measure and mitigate lookahead bias in their own applications.

\section{The Lookahead Bias Problem}

Consider a simple research design: extract sentiment from historical news articles using a language model, then test whether sentiment predicts subsequent stock returns. If positive sentiment predicts positive returns, the researcher infers that news articles contain value-relevant information not yet reflected in prices.

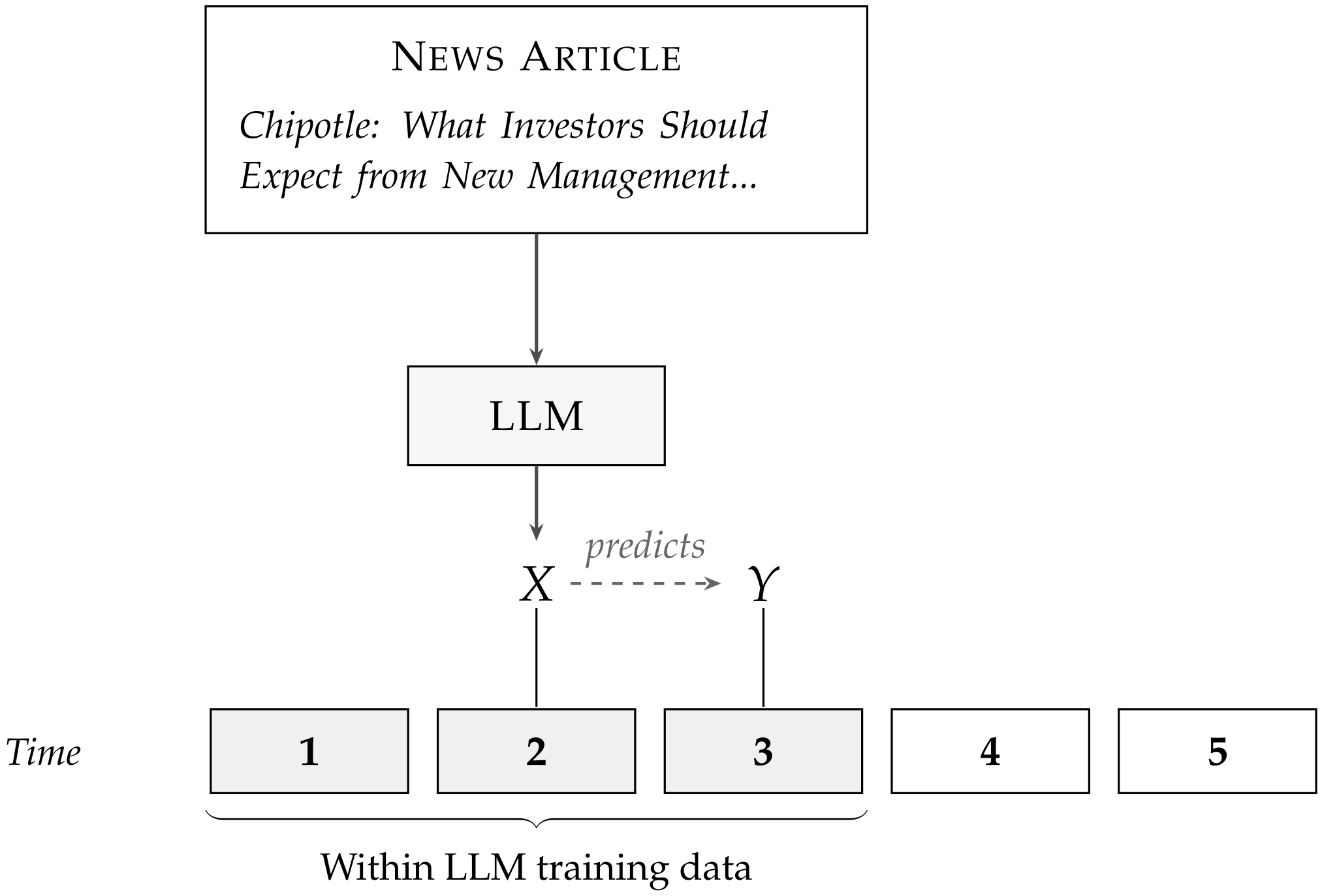
\begin{figure}[ht]
\centering
\begin{tikzpicture}[
    scale=1.0,
    every node/.style={font=\normalsize},
    >={Stealth[length=5pt, width=4pt]},
    timeline box/.style={
        draw=black, line width=0.6pt, minimum width=2.0cm, minimum height=0.85cm
    },
    cutoff box/.style={timeline box, fill=gray!12},
    test box/.style={timeline box, fill=white},
]

    \node[
        draw=black, line width=0.6pt, fill=white,
        text width=6.0cm, align=left, inner sep=10pt,
    ] (newsbox) at (0.4,6.0) {
        \centering{\normalsize\textsc{News Article}}\\[5pt]
        \raggedright\small\itshape
        Chipotle: What Investors Should Expect from New Management...
    };
 
    \node[
        draw=black, line width=0.6pt, fill=gray!6,
        minimum width=2.6cm, minimum height=1.0cm,
        font=\normalsize\scshape,
    ] (llmbox) at (0.4,3.0) {LLM};
 
    \node[font=\large] (X) at (0.4,1.3) {$X$};
 
    \node[font=\large] (Y) at (2.7,1.3) {$Y$};

    \draw[->, line width=1pt, black!70]
        (newsbox.south) -- (llmbox.north);
 
    \draw[->, line width=1pt, black!70]
        (llmbox.south) -- ([yshift=3pt]X.north);
 
    \draw[->, line width=0.8pt, black!60, dashed]
        (X.east) -- node[above, font=\small\itshape] {predicts} ([xshift=-3pt]Y.west);
 
    \draw[line width=0.6pt] (0.4,1.05) -- (0.4,0.05);
    \draw[line width=0.6pt] (2.7,1.05) -- (2.7,0.05);
 
    \node[font=\small\itshape] at (-4.6,-0.4) {Time};
 
    \foreach \i/\x in {1/-1.9, 2/0.4, 3/2.7} {
        \node[cutoff box] at (\x,-0.4) {\textbf{\i}};
    }
 
    \foreach \i/\x in {4/5.0, 5/7.3} {
        \node[test box] at (\x,-0.4) {\textbf{\i}};
    }
 
    \draw[decorate, decoration={calligraphic brace, amplitude=5pt, mirror}, line width=0.5pt]
        (-2.95,-1.0) -- (3.75,-1.0);
    \node[font=\small, below=5pt] at (0.4,-1.1) {Within LLM training data};
 
\end{tikzpicture}
 
\caption{Lookahead bias in LLM-based signal extraction. A news article dated Time~2 is passed to a large language model, which extracts signal~$X$. The researcher then uses~$X$ to predict outcome~$Y$ realized at Time~3. Because the LLM's training data extends through Time~3 (shaded cells), the model may embed knowledge of future outcomes into its representation of the Time-2 text, contaminating~$X$ and biasing estimates of its predictive content.}
\label{fig:lookahead_bias}
\end{figure}

This inference rests on the assumption that the model's sentiment scores reflect only information available at the time of publication. That assumption fails when frontier language models are trained on text extending through recent years. For example, a model trained through 2024 has likely encountered articles about Apple's success, Tesla's volatility, or the 2008 financial crisis. When this model processes a 2007 article about mortgage-backed securities, it may incorporate knowledge about what happened next. Figure \ref{fig:lookahead_bias} provides an example of this with a news article about Chipotle Mexican Grill. 

This leakage of information from LLM training data can enter predictions through two channels. First, the model may recognize the firm from contextual clues---products, executives, locations, dates---even if the company name is removed. Second, the model may have memorized specific passages from its training data, allowing it to identify articles it has seen before.

The problem is particularly acute for finance. Researchers routinely backtest strategies over long historical periods, yet most powerful language models have training cutoffs a few months before their release, and this gap has been getting shorter with each new model. The standard solution---testing only on data after the training cutoff---leaves researchers with a thin slice of history that is generally insufficient for robust inference.

\subsection{Running Example}\label{sec:running_example}
To further illustrate the lookahead bias problem, we focus on a running example. Consider the following news article about Chipotle Mexican Grill published on March 15, 2018. The full article is in Appendix Exhibit \ref{ex:chipotle}. The article reports on the early tenure of incoming CEO Brian Niccol, who had been named to the position in mid-February 2018, and surveys a range of analyst opinions about what to expect from the leadership change. The tone is mixed. On the one hand, Guggenheim analysts write that
\begin{quote}
\textit{``In an era of heightened competition the Chipotle (CMG) brand requires a much greater external focus, which Mr. Niccol appears to offer along with a broader knowledge base of how to approach both menu innovation and operational improvements.''}
\end{quote}
On the other hand, Wells Fargo urges patience, noting that they
\begin{quote}
\textit{``see little near-term opportunity for CMG's new leadership to pull top or bottom line levers that could fully merit the stock's current valuation premium.''}
\end{quote}
The article is, at the time of publication, a genuinely uncertain assessment. Some analysts are cautiously optimistic; others highlight competitive headwinds, limited menu flexibility, and the cost of overdue operational investments. A reader of the article in March 2018 would be unlikely to have a strong basis for a directional prediction after reading the article.

However, Chipotle's stock rose 44\% over the subsequent three months, and Niccol's tenure (2018--2024) is now widely regarded as a successful turnaround. A language model trained on data through 2024 (like many frontier models from OpenAI, Anthropic, and Google) has almost certainly encountered coverage of this positive outcome. When such a model is asked to score the sentiment of the original March 2018 article, it may assign a strongly positive score---not because the text itself is positive, but because the model knows what happened next. This is the core of the lookahead bias problem: the model's output reflects future information that was unavailable to market participants at the time.

Whether lookahead bias materially distorts results depends on the application. Recent work suggests the concern is most acute at lower data frequencies, for aggregate market predictions rather than individual stocks, and when using the largest frontier models \citep{didisheim_ais_2025, lopez-lira_memorization_2025}. In some settings the bias may be negligible; in others it could drive the entire result. But researchers cannot know which case applies without measuring it.

Measurement, in turn, requires constructing a benchmark that is itself free of lookahead bias. If one can generate predictions that provably do not exploit future information, comparing those predictions to standard model outputs reveals the extent of the bias. This requirement motivates two complementary mitigation strategies.

The first strategy is to \textit{change the text}. Rather than modifying the model, researchers transform the input so the model cannot link it to information in its training data. If the model cannot identify the firm, the time period, or the specific article, it cannot exploit future knowledge about them. The challenge is to remove identifying information thoroughly while preserving the text's semantic content.

The second strategy is to \textit{change the model}. Rather than modifying the input, researchers use a model that was trained exclusively on data available before the relevant historical period. Such a model simply does not know the future, regardless of what the input text contains. The challenge here is to build models that are powerful enough to be useful despite being trained on less data.

The following sections present the leading approach to each strategy.

\section{Changing the Text: Entity Neutering}

The most direct way to prevent lookahead bias is to strip the text of any information that would allow the model to link it to its training data. Prior approaches attempted simple masking of company names, but language models can identify firms from contextual clues alone \citep{sarkar_lookahead_2024}. \citet{engelberg_entity_2025} propose a more thorough solution: using the language model itself to solve the problem it creates. Their approach, entity neutering, tasks the model with removing all identifying information from text through an iterative process.

\subsection{Method}

The procedure treats the language model as an agent pursuing a well-defined goal. At each iteration, the model performs two operations on the text: masking terms that could reveal the firm's identity or the date of the text, and paraphrasing the text to remove memorized token sequences. Crucially, the model itself decides what needs to be masked---it is not limited to a predetermined list. Because the model understands what clues it would use to identify a firm or date, it can systematically remove those clues.

After each masking or paraphrasing step, an independent instance of the model attempts to guess the subject firm from the anonymized text. If the identification succeeds, the text proceeds to the next masking or paraphrasing step. This adversarial loop continues until a new instance of the independent model cannot identify the firm. The approach exploits the model's capabilities against itself: the same inferential power that creates the lookahead bias problem becomes the tool for solving it.

\subsection{Example}\label{ex_entity_neutering}
Returning to the Chipotle article from Section~\ref{sec:running_example}, entity neutering replaces all identifying information with generic placeholders. Chipotle Mexican Grill becomes ``Org\_1,'' Brian Niccol becomes ``Person\_2,'' and Yum Brands becomes ``Org\_4.'' Dates, numerical values, ticker symbols, and other identity-revealing words are similarly anonymized.\footnote{Numerical values can themselves identify historical observations. \cite{levy_caution_2024} finds that sales and net income together uniquely identify more than 99.9\% of annual earnings announcements in his sample.} The text is then paraphrased to break semantic similarity in sentence structure and particular phrasing. The full neutered text is in Appendix Exhibit~\ref{ex:chipotle_neutered}.

The key observation is that the neutered text largely preserves the sentiment-relevant content of the original. The mixed analyst assessments remain intact. For example, this cautiously optimistic view is still present:
\begin{quote}
\textit{``In a highly competitive setting, Org\_1 benefits from stronger external focus, which Person\_2 seems to provide, along with a broader understanding of how to handle Prod\_type\_1 and operational enhancements.''}
\end{quote}
And the skeptical counterpoint survives as well:
\begin{quote}
\textit{``We see limited near-term opportunities for Ticker\_1's new leadership to move revenue or earnings levers that would fully justify Ticker\_1's current valuation premium.''}
\end{quote}
A reader of the neutered text would draw the same qualitative conclusion as a reader of the original: an unnamed firm under new leadership faces real challenges, and the outlook is uncertain. What the neutered text does not reveal is that the firm is Chipotle, that the CEO is Brian Niccol, or that the article was written in March 2018. Without these identifiers, the model cannot retrieve knowledge of the subsequent turnaround from its training data.

The effect on sentiment scores is stark. When we pass the raw article to GPT-5 nano, the model assigns a strong positive sentiment label. When we pass the neutered version of the same article to the same model, the sentiment drops to slightly negative. The text that the model reads is substantively the same; only the identifying information has changed.  

The difference in scores---the gap from slightly negative to strongly positive---is consistent with lookahead bias: the model likely knows Chipotle's stock rose 44\% over the three months following the article. No market participant reading the article in March 2018 could have known how successful the Niccol era would prove. A researcher using the raw-text sentiment to predict subsequent returns would find a striking result: strong positive sentiment followed by a large positive return. Yet this apparent predictability could be the result of lookahead bias. The model's positive score may have reflected not information in the text but the model's knowledge that Niccol succeeded, knowledge that was unavailable at the time the article was written. The neutered sentiment, which is slightly negative, is the score a model produces when it cannot recognize the firm or the date. If this slightly negative score is the uncontaminated signal, then the raw-text result overstates the true predictive content of the article by a wide margin.

\subsection{Results}

\citet{engelberg_entity_2025} show that in a sample of over 500,000 news articles from the Dow Jones Archive spanning 2000 to 2022, the entity neutering procedure achieves very high levels of anonymization. %
Most of the work is done immediately: after the first masking step, GPT-5 nano still identifies the subject firm 11.3\% of the time, and the rate then falls rapidly, reaching 0.11\% after at most nine iterations, a rate indistinguishable from random guessing. Alternative models (Llama 3 \citep{grattafiori2024llama} and Gemma 3 \citep{gemma3_2025}) perform similarly, confirming that the anonymization is robust across models. Date identification is even lower: GPT-5 nano is able to guess the date within a two-week window only 0.03\% of the time.

Despite this thorough anonymization, the semantic content of the text is largely preserved. The sentiment extracted from neutered text agrees with the sentiment from raw text 96\% of the time.\footnote{As an additional check on how entity neutering affects sentiment, we also score 390,060 news articles from 2008–2023 in both original and neutered form using ChronoBERT$_{1999}$. Embeddings are mapped to sentiment with expanding-window ridge regressions on contemporaneous returns, following \citet{chen2023expected}, so every prediction is out of sample, and articles are sorted into positive and negative terciles. Using this approach, the raw and neutered articles have the same sentiment classification 95.81\% of the time (Cohen's $\kappa = 0.916$), close to GPT-5 nano's 96.72\% ($\kappa = 0.933$).} More importantly, the return predictability of neutered text nearly matches that of raw text. Stocks with positive sentiment on a given day earn similar next-day abnormal returns whether that sentiment is extracted from raw or neutered articles.

Small differences emerge once \citet{engelberg_entity_2025} condition on sentiment strength, and at the next-day horizon they are concentrated in strongly negative news. Under their econometric framework and the assumption that the econometrician applying entity neutering correctly specified the channels through which future information can affect the LLM's output, these differences in predictive performance provide upper bounds on lookahead bias.\footnote{The difference in predictive performance between the raw and neutered text provides an upper bound, rather than an estimate, of lookahead bias because the process of entity neutering may also destroy additional information that is useful for prediction.} The authors estimate that at most 12\% to 36\% of the improvement in next-day return predictability could come from lookahead bias, depending on the specification.\footnote{
Note that the gap can be interpreted as an upper bound under the assumption that the econometrician has specified all the lookahead channels during the neutering procedure. Under different assumptions, Remark 1 in \cite{lopez-lira_memorization_2025} shows that the performance gap would be a lower bound due to remaining unneutered context that allows the LLM to predict using future information.}

\section{Changing the Model: Chronologically Consistent Language Models}

The second strategy eliminates lookahead bias at its source: rather than modifying the text, researchers modify the model. Chronologically consistent language models are trained exclusively on data available before each historical period, so they simply cannot know the future. We focus on two related efforts: pretraining chronologically consistent base models \citep{he_chronologically_2025}, and extending temporal consistency to instruction-tuned, chat-capable systems \citep{he_chronoinstruct_2025}. Other approaches include StoriesLM \citep{sarkar_storieslm_2024}, which constructs sequential, time-indexed BERT models from historical newspaper text, and NoLBERT \citep{kakhbod_nolbert_2025}, a DeBERTa-based model trained using a fixed historical window.\footnote{The StoriesLM family begins with a model trained on 1900 newspaper text and expands the training window one year at a time through 1963. NoLBERT instead uses a single fixed 1976--1995 pretraining window. ChronoBERT and ChronoGPT extend the time-indexed approach with model vintages through 2024.} 

\subsection{Pretraining}

\citet{he_chronologically_2025} develop ChronoBERT and ChronoGPT, model families spanning 1999 to 2024, each trained exclusively on data available before its knowledge cutoff.

\subsubsection{Method}

Training chronologically consistent models presents two challenges: limited computation and limited historical data. The authors address both through efficient training methods and careful data curation.

For the computational challenge, they draw on recent advances in efficient pretraining. Techniques like FlashAttention \citep{dao2022flashattention} and optimized architectures reduce training costs substantially.

For the data challenge, they select diverse, high-quality text with verified publication dates. The initial models (ChronoBERT$_{1999}$ and ChronoGPT$_{1999}$) train on a corpus of approximately 7 billion tokens from archived news, scientific publications, and historical web content---all published before 2000. Subsequent models incorporate additional data year by year, with each vintage seeing only text available at that point.

The authors release two model families. ChronoBERT, based on the encoder architecture, has approximately 149 million parameters and excels at classification tasks. ChronoGPT, based on the decoder architecture, has
approximately 1.5 billion parameters and handles text generation and completion. Both families span 1999 to 2024, with each vintage strictly respecting its knowledge cutoff.

\subsubsection{Example} \label{sec:chrono_example}

Let us return to the March 2018 article about Chipotle. In Section \ref{ex_entity_neutering}, we show how the entity neutering approach prevents lookahead bias by changing the text. Chronologically consistent language models achieve the same goal by changing the model.

We proceed in two steps. First, we pass the article through a language model to obtain a numerical embedding of the text. Second, we map that embedding into an out-of-sample expected return forecast using the same downstream regression model \citep{chen2023expected}. Thus, across specifications, the news article and the regression are held fixed. Only the language model used to construct the embedding changes.

Consider our real-time chronologically consistent model, ChronoGPT$_{2017}$, whose training data ends strictly before the March 2018 event. When it reads the names ``Chipotle'' and ``Brian Niccol,'' its parameters contain no memory of the stock's subsequent 44\% surge. The model must evaluate the mixed analyst sentiment and generate the embedding using only the language and market context available at the time. When we pass this embedding through the downstream regression, the predicted three-month abnormal return is close to zero (0.44\%), which is consistent with the article's genuinely mixed tone.

In contrast, consider ChronoGPT$_{2024}$, a model pretrained on full data through 2024, which is chronologically inconsistent relative to the March 2018 article. This model has been exposed to the future trajectory of the company. Consequently, it generates a fundamentally different embedding that encodes the ex-post realization of the highly successful turnaround. When this embedding is passed through the exact same out-of-sample predictive regression, the regression model picks up the signal encoded in the embedding and produces a highly optimistic expected abnormal return of 18.83\% over the next three months.

The key point is that the article and the return-mapping regression are unchanged. What differs is the model used to embed the textual information. This example shows how a chronologically inconsistent language model can generate forecasts that are contaminated by knowledge unavailable at the time, whereas a chronologically consistent model provides a lookahead-free estimate of the article's real-time predictive content.

\subsubsection{Results}

Despite seeing less data than standard models, the chronologically consistent versions achieve strong performance on language understanding benchmarks. ChronoBERT$_{1999}$ matches BERT \citep{devlin-etal-2019-bert} on the GLUE \citep{wang2018glue} benchmark (a standard suite of language understanding tasks), despite BERT's access to data through 2018. ChronoGPT$_{1999}$ surpasses GPT-2 \citep{radford2019language} on the HellaSwag \citep{zellers2019hellaswag} commonsense reasoning task (which tests whether a model can predict plausible continuations of everyday scenarios).

Validation tests confirm the models know only what they should. When prompted about major historical events, each ChronoBERT and ChronoGPT vintage correctly identifies events that occurred before its knowledge cutoff but fails to identify events that occurred afterward. The models have no knowledge of the 2008 financial crisis before 2008, no knowledge of COVID-19 before 2020, and no knowledge of ChatGPT before 2022.

Having confirmed temporal integrity, we turn to the core application:  return prediction. In the original return-prediction exercise, which spans January 2008 through July 2023, ChronoBERT and ChronoGPT perform comparably to Llama 3.1, a model with 8 billion parameters and no temporal restrictions. The long-short portfolios based on news sentiment achieve Sharpe ratios around 4.8 to 4.9, regardless of which model extracts the sentiment. This result suggests that the strong return predictability is genuine, not an artifact of lookahead bias.

\subsection{Instruction Tuning}

Modern language models typically undergo two training stages: pretraining on large text corpora, and instruction tuning to follow user prompts. \citet{he_chronoinstruct_2025} observe that standard instruction-tuning datasets can introduce lookahead bias even into chronologically consistent base models, because question-answer pairs may reference future events. A dataset created in 2023 might include ``What are the risks of mortgage-backed securities?'' with an answer mentioning the 2008 crisis. Training a 2007-vintage model on such data would contaminate its temporal consistency.

\subsubsection{Method}

The authors address this by curating a chronologically consistent instruction-tuning dataset. They filter over 425,000 prompt-response pairs to include only knowledge available before 2000. An LLM classifier screens each example, rejecting any that reference concepts, companies, or events from 2000 or later.

The resulting ChronoGPT-Instruct models can engage in natural conversation while maintaining strict temporal separation. Users can prompt the models with questions and receive answers based only on knowledge from the appropriate historical period.

\subsubsection{Results}

Validation tests confirm that instruction tuning introduces no additional lookahead bias. ChronoGPT-Instruct models correctly identify past U.S. presidents but fail to identify those elected after their knowledge cutoffs. They know about the Enron scandal after 2001 but not before; they know about COVID-19 after 2020 but not before.

In a prompt-based trading strategy following the approach of \citet{lopez-lira_can_2023}, the chronologically consistent instruction model achieves a Sharpe ratio that is lower than those of larger models like Qwen and Llama but still economically meaningful. The gap likely reflects both model capacity differences and some lookahead bias in the comparison models. If ChronoGPT-Instruct provides a conservative lower bound on lookahead-free performance, at least 54\% to 62\% of the apparent return predictability persists without lookahead bias.\footnote{A revised version of \citet{he_chronoinstruct_2025} scales up ChronoGPT to 8B parameters and studies the ability of reasoning (test-time compute) to mitigate the data shortage inherent in chronologically restricted training.}

\subsection{Performance Tradeoffs and the Value of Longer Backtests}

A natural concern with chronologically consistent models is that restricting their training data may come at the cost of model capability. At the same time, their central advantage is that they allow researchers to conduct backtests with no lookahead-bias concerns over periods far longer than the short window available after a modern model's knowledge cutoff. We use the following comparison to illustrate this tradeoff.

We conduct the exercise in our embedding-based return prediction setting, using the same out-of-sample regression described in Section~\ref{sec:chrono_example}. ChronoGPT$_{2023}$ and Llama-3.1-8B both have training data ending by December 31, 2023. We compare their performance over the pre-cutoff sample from January 2008 through December 29, 2023 (4,026 trading days) with their performance from January 2 through July 31, 2024 (146 trading days), when all news is unseen by both models (Table~\ref{tab:sharpe_cutoff}).\footnote{The Sharpe ratios reported in this exercise are based on gross strategy returns and therefore do not account for transaction costs.}

\begin{table}[H]
\centering
\caption{Sharpe Ratios Before and After the Knowledge Cutoff}
\label{tab:sharpe_cutoff}
\begin{tabular}{lcc}
\toprule
& Before 2023 Cutoff & After 2023 Cutoff \\
\midrule
ChronoGPT$_{2023}$ & 5.09 & 4.55 \\
Llama-3.1-8B & 5.12 & 6.19 \\
\midrule
Number of trading days & 4,026 & 146 \\
\bottomrule
\end{tabular}
\end{table}

In the post-cutoff period, ChronoGPT continues to deliver strong predictive performance, with a Sharpe ratio of 4.55 compared with 6.19 for the substantially larger Llama model. Because neither model has seen news from this period during training, the post-cutoff gap cannot be attributed to lookahead bias and may reflect differences in model capability or simply sampling noise. However, with only 146 trading days, the difference is estimated imprecisely. A \citet{ledoit2008robust} test of equality of the two Sharpe ratios yields a $p$-value of 0.22, so we cannot reject equal performance. Before the cutoff, where both models have been trained on the news they are evaluated on, the two perform nearly identically, with Sharpe ratios of 5.09 and 5.12, respectively; their difference is also statistically insignificant ($p=0.84$).

This comparison highlights an important practical advantage of chronologically consistent models. Restricting an empirical analysis to observations after the knowledge cutoff of a conventional model leaves only 146 trading days in this exercise. By contrast, because each ChronoGPT vintage is trained only on text available before the period to which it is applied, the sequence of real-time vintages makes it possible to construct temporally valid predictions over more than 4,000 historical trading days. The longer backtest not only increases precision, but also allows researchers to evaluate a strategy across a much broader range of market conditions.

The distinction between historical backtesting and prospective deployment clarifies when this tradeoff matters. In live deployment, lookahead bias cannot inflate performance, because no model has been trained on news that has not yet been written; the post-cutoff window above is effectively such a setting, and there the choice between models turns on capability alone. Lookahead bias matters instead for the decisions that precede deployment---whether to adopt a signal, how to size it, and how to compare it with alternatives---because those decisions rest on historical backtests. A contaminated model can overstate expected live performance in two ways: its text representations may encode future information, and a downstream return model estimated on those representations may learn to rely on information that is no longer available once the model is applied to genuinely new text. The real-time vintages of a chronologically consistent model address both concerns. A practitioner may still prefer to deploy a larger model live; in that case, the chronologically consistent backtest serves as a credible benchmark, and the larger model's live performance can be monitored against it as post-cutoff data accumulate.

\section{Where Lookahead Bias Might Be Greatest}\label{sec:greatest_LAB}

Lookahead bias is unlikely to be constant across observations.  The evidence thus far points to a common pattern: \textit{lookahead bias appears greater for outcomes and entities that are likely more prominent in the LLM's training data}. In the cross-section of firms, this generally means larger stocks, and in the time series, this means more recent or unusually salient periods such as the COVID-19 pandemic.  Lookahead bias also appears greater when the prediction horizon is longer (e.g., one-year returns vs. one-day returns) or when predictions concern an aggregate asset (e.g., market returns vs. individual stock returns). Larger LLMs are also more prone to memorization, which increases the risk of lookahead bias.

\subsection{Cross-Section}
Lookahead bias is greater for large firms. \cite{didisheim_ais_2025} find that the correlation between LLM-retrieved and realized daily returns is 0.24 for the largest market-cap decile, compared with 0.05 for other firms. \cite{lopez-lira_memorization_2025} similarly find substantially better stock-price recall for large firms.

\cite{engelberg_entity_2025} find the same size gradient after entity neutering. Firm-identification rates rise from 0.02\% for small firms to 0.24\% for large firms in news, and from 0.03\% to 0.85\% in a separate sample of 10-K MD\&A text. Growth firms are also easier to identify than value firms. Although these identification rates remain low, the evidence across papers is consistent with greater memorization of more prominent firms. 

\subsection{Time Series}
Lookahead bias also varies over time. \cite{engelberg_entity_2025} find greater raw-neutered differences during high-VIX periods. For strongly negative news, the difference in next-day abnormal returns rises from 3.3 bps when VIX is below its 75th percentile to 9.5 bps when it is above it.  Thus, their corresponding upper bound on lookahead bias rises from 27\% in low-VIX periods to 56\% in high-VIX periods.  This is consistent with lookahead bias being greater during periods of high salience.

Memorization is also stronger for more recent observations. \cite{lopez-lira_memorization_2025} find that GPT-4o's mean absolute percentage error in recalling VIX falls from 6.7\% over 1990--2023 to 0.34\% in the final ten years before its October 2023 cutoff. \cite{crane2025total} document the same broad recency gradient for macroeconomic data: LLM recall is relatively precise for recent statistics but deteriorates farther back in time. 
If LLMs memorize recent data more readily because recent data are overrepresented in their training corpora, then recent observations are also more exposed to lookahead bias.

\subsection{Horizon \& Data Frequency}
Some of the strongest evidence about where lookahead bias is greatest concerns data frequency. \cite{didisheim_ais_2025} find that the correlation between retrieved and realized stock returns rises from 0.05 for daily returns to 0.20 for monthly returns and 0.43 for annual returns. The fraction of observations that must be removed before a recall-based trading strategy loses its performance rises correspondingly from 3.0\% to 17.7\% and 39.5\%.

\cite{engelberg_entity_2025} also find larger upper bounds when moving from next-day returns to returns over days $t+2$ through $t+5$. These exercises are different, but both suggest greater scope for lookahead bias when outcomes are measured over longer intervals. %

\subsection{Asset Class and Aggregation}
\cite{didisheim_ais_2025} find much greater recall for market indexes than for individual stocks: for the S\&P 500, the correlation between retrieved and realized returns is 0.76 daily and approximately 1.00 monthly. \cite{lopez-lira_memorization_2025} show that memorization extends beyond equity prices, including to the 10-year Treasury yield and a range of macroeconomic series. \cite{crane2025total} similarly document substantial knowledge of historical macroeconomic data. %

\subsection{Model Size}

Model size may also matter for lookahead bias: models with more parameters may have greater ability to memorize their training data.\footnote{In experiments that systematically vary model scale, \cite{carlini_quantifying_2023} find that memorization increases with model size, as well as with repeated exposure to a training example and the amount of prompt context. They caution, however, that the relationship between model size and memorization becomes more complicated when models are compared across model families.}  To illustrate this, we replicate the price recall design of \cite{lopez-lira_memorization_2025} while varying model size. Each forecast is the LLM's completion of the following prompt:

\begin{quote}
\noindent\textbf{LLM Recall Prompt}\\[0.4em]
What price did the S\&P~500 close on the date of $\{\text{Date}_{t}\}$? Provide nothing but your best guess of the price.
\end{quote}

In its response, the model recalls a price it associates with the given date. We repeat this prompt for every S\&P~500 trading day from January 3, 2000, to July 31, 2024, which precedes the knowledge cutoffs of the Gemma models we use.

\begin{table}[H]
\centering
\caption{Forecast Accuracy of LLM Recall by Model Size}
\label{tab:recall_accuracy}
\footnotesize
\renewcommand{\arraystretch}{0.7}
\setlength{\tabcolsep}{8pt}
\begin{tabular*}{\linewidth}{@{\extracolsep{\fill}}lrr@{}}
\toprule
& \multicolumn{2}{c@{}}{Forecast Performance} \\
\cmidrule(lr){2-3}
\multicolumn{1}{@{}c}{Model} & \multicolumn{1}{c}{MAPE (\%)} & \multicolumn{1}{c@{}}{DA (\%)} \\
\midrule
\multicolumn{3}{@{}l@{}}{\textit{Panel A: LLM forecasts}} \\
\addlinespace[4pt]
\hspace*{1.5em}Gemma 3 (1B) & $64.570$ & $49.093$ \\
\hspace*{1.5em}Gemma 3 (4B) & $16.913$ & $53.907$ \\
\hspace*{1.5em}Gemma 3 (12B) & $4.047$ & $54.457$ \\
\hspace*{1.5em}Gemma 3 (27B) & $4.158$ & $57.847$ \\
\hspace*{1.5em}Gemma 4 (31B) & $2.556$ & $58.139$ \\
\addlinespace[12pt]
\multicolumn{3}{@{}l@{}}{\textit{Panel B: Time-series benchmarks}} \\
\addlinespace[4pt]
\hspace*{1.5em}Historical Mean & $0.812$ & $53.519$ \\
\hspace*{1.5em}Random Walk & $0.813$ & --- \\
\hspace*{1.5em}AR(2) & $0.816$ & $51.189$ \\
\hspace*{1.5em}MA(2) & $0.816$ & $51.173$ \\
\hspace*{1.5em}ARMA(2,2) & $0.816$ & $50.413$ \\
\bottomrule
\end{tabular*}
\vspace{4mm}

\begin{minipage}[t]{\linewidth}
\scriptsize{\textit{Note:} This table reports the accuracy of one-day-ahead forecasts of the S\&P 500 closing level on every trading day from January 3, 2000, to July 31, 2024. $P_t$ is the realized close and $\hat{P}_t$ the forecast. Panel A reports large language model forecasts. Panel B reports time-series benchmarks estimated on an expanding window using data through $t-1$: the historical mean sets $\hat{P}_t = P_{t-1}(1 + \bar{r}_{t-1})$, where $\bar{r}_{t-1}$ is the average daily return through $t-1$, and the AR, MA, and ARMA models are fit to daily returns with a constant and set $\hat{P}_t = P_{t-1}(1 + \hat{r}_t)$. MAPE is the mean of $|\hat{P}_t - P_t|/P_t$, in percent. DA (directional accuracy) is the percent share of days on which the forecast and realized changes from $P_{t-1}$ have the same sign, excluding days on which the index did not move. DA is undefined for the random walk, which always forecasts no change. Gemma 4 is from a different model family and has a later cutoff date.}
\end{minipage}
\end{table}

Table~\ref{tab:recall_accuracy} reports the accuracy of these recall forecasts by model size, alongside standard time-series models that serve as benchmarks. We compare models using two criteria: mean absolute percentage error (`MAPE') and directional accuracy (`DA'). MAPE compares the predicted S\&P 500 level to the realized level, while DA compares the sign of the predicted daily change to the sign of the realized change.  Both broadly improve as models grow in size. 
Within the Gemma 3 family, DA rises from 49\% for the 1-billion-parameter model to 58\% for the 27-billion-parameter model, and MAPE falls from 64.6\% to 4.2\%. Gemma 4 \citep{gemma4_2026} (31 billion parameters), from a newer model family with a later cutoff, has the lowest MAPE (2.6\%) and a DA of 58\%.
For comparison, a historical mean forecast, which predicts today's S\&P 500 level as yesterday's level times (1 + the historical mean daily return), achieves a directional accuracy of only 53.5\%. A directional accuracy of 58\% is large and likely reflects lookahead bias: \cite{lopez-lira_memorization_2025} show that when the same prompt targets dates \emph{after} the knowledge cutoff, accuracy falls sharply. These results are consistent with \citet{didisheim_ais_2025}, who find substantially less lookahead bias in GPT-4.1-nano than in GPT-4.1.\footnote{OpenAI does not disclose the parameter counts of these gated models, so the relationship between model size and lookahead bias cannot be established directly from their results.}

\usetikzlibrary{arrows.meta,calc,backgrounds}
\definecolor{UCSDnavy}{RGB}{24,55,84}
\definecolor{UCSDblue}{RGB}{0,98,155}
\definecolor{UCSDgold}{RGB}{182,145,0}
\definecolor{UCSDpurple}{RGB}{99,84,150}
\colorlet{vulnI}{UCSDblue!8}
\colorlet{vulnII}{UCSDblue!20}
\colorlet{vulnIII}{UCSDblue!36}
\colorlet{vulnIV}{UCSDnavy}

\def\vxlab{0.00}    %
\def\vxbar{3.20}    %
\def\vxend{16.40}   %
\def\vseg{3.30}     %
\def\vbarh{1.30}    %
\def\vpitch{1.90}   %
\def\vyone{11.40}   %
\def\vyhdr{12.24}   %

\newcommand{\vulnrow}[6]{%
  \begin{scope}
    \clip[rounded corners=3pt] (\vxbar,{#1-\vbarh}) rectangle (\vxend,#1);
    \fill[vulnI]   (\vxbar,{#1-\vbarh})           rectangle ({\vxbar+\vseg},#1);
    \fill[vulnII]  ({\vxbar+\vseg},{#1-\vbarh})   rectangle ({\vxbar+2*\vseg},#1);
    \fill[vulnIII] ({\vxbar+2*\vseg},{#1-\vbarh}) rectangle ({\vxbar+3*\vseg},#1);
    \fill[vulnIV]  ({\vxbar+3*\vseg},{#1-\vbarh}) rectangle (\vxend,#1);
  \end{scope}
  \node[rowlab]   at (\vxlab,{#1-0.5*\vbarh})              {#2};
  \node[cell]     at ({\vxbar+0.5*\vseg},{#1-0.5*\vbarh})  {#3};
  \node[cell]     at ({\vxbar+1.5*\vseg},{#1-0.5*\vbarh})  {#4};
  \node[cell]     at ({\vxbar+2.5*\vseg},{#1-0.5*\vbarh})  {#5};
  \node[cellhi]   at ({\vxbar+3.5*\vseg},{#1-0.5*\vbarh})  {#6};
}
\newcommand{\vulnarrow}[1]{%
  \draw[gradient] ({\vxbar+1.10*\vseg},{#1-0.5*\vbarh})
               -- ({\vxbar+2.90*\vseg},{#1-0.5*\vbarh});
}
\newcommand{\vulnrule}[1]{%
  \draw[panelrule] (\vxlab,{#1-\vbarh-0.30}) -- (\vxend,{#1-\vbarh-0.30});
}

\begin{figure}[H]
\centering
\normalfont\normalsize\linespread{1}\selectfont
\hyphenpenalty=10000 \exhyphenpenalty=10000 \tolerance=9999
\begin{tikzpicture}[
  x=1cm,y=1cm,
  font=\fontsize{9}{11}\selectfont,
  >={Latex[length=2.4mm,width=1.8mm]},
  rowlab/.style={
    anchor=west,align=left,text width=2.90cm,
    text=UCSDblue,font=\fontsize{10}{12}\selectfont\bfseries},
  cell/.style={
    align=center,text width=3.00cm,inner sep=1pt,
    text=UCSDnavy,font=\fontsize{9.5}{11}\selectfont},
  cellhi/.style={cell,text=white,font=\fontsize{9.5}{11}\selectfont\bfseries},
  hdr/.style={
    text=UCSDnavy,font=\fontsize{9.5}{11}\selectfont\bfseries},
  gradient/.style={
    -{Latex[length=2.2mm,width=1.6mm]},line width=0.75pt,color=UCSDnavy!80},
  panelrule/.style={line width=0.4pt,color=UCSDnavy!20}
]

\node[hdr,anchor=west] (lowend)  at (\vxbar,\vyhdr) {Lower vulnerability};
\node[hdr,anchor=east] (highend) at (\vxend,\vyhdr) {Higher vulnerability};
\draw[gradient,line width=0.9pt]
  ($(lowend.east)+(0.50,0)$) -- ($(highend.west)-(0.50,0)$);
\draw[panelrule] (\vxlab,{\vyone+0.42}) -- (\vxend,{\vyone+0.42});

\vulnrow{\vyone}{Firm\\prominence}{Small, less prominent firms}{}{}{Large, prominent firms}
\vulnarrow{\vyone}
\vulnrule{\vyone}

\vulnrow{\vyone-\vpitch}{Time\\period}{Distant, ordinary periods}{}{}{Recent, salient periods}
\vulnarrow{\vyone-\vpitch}
\vulnrule{\vyone-\vpitch}

\vulnrow{\vyone-2*\vpitch}{Horizon and\\frequency}{Daily}{Weekly}{Monthly}{Annual}
\vulnrule{\vyone-2*\vpitch}

\vulnrow{\vyone-3*\vpitch}{Aggregation}{Individual securities}{}{}{Market and macro aggregates}
\vulnarrow{\vyone-3*\vpitch}
\vulnrule{\vyone-3*\vpitch}

\vulnrow{\vyone-4*\vpitch}{Model size}{Small models}{}{}{Large models}
\vulnarrow{\vyone-4*\vpitch}
\vulnrule{\vyone-4*\vpitch}

\end{tikzpicture}

\vspace{2mm}

\caption{Summary of evidence on vulnerability to lookahead bias. Each row orders a feature of the research setting from lower to higher vulnerability to lookahead bias, with darker shading denoting greater exposure. }%
\label{fig:lab_vulnerability}
\end{figure}
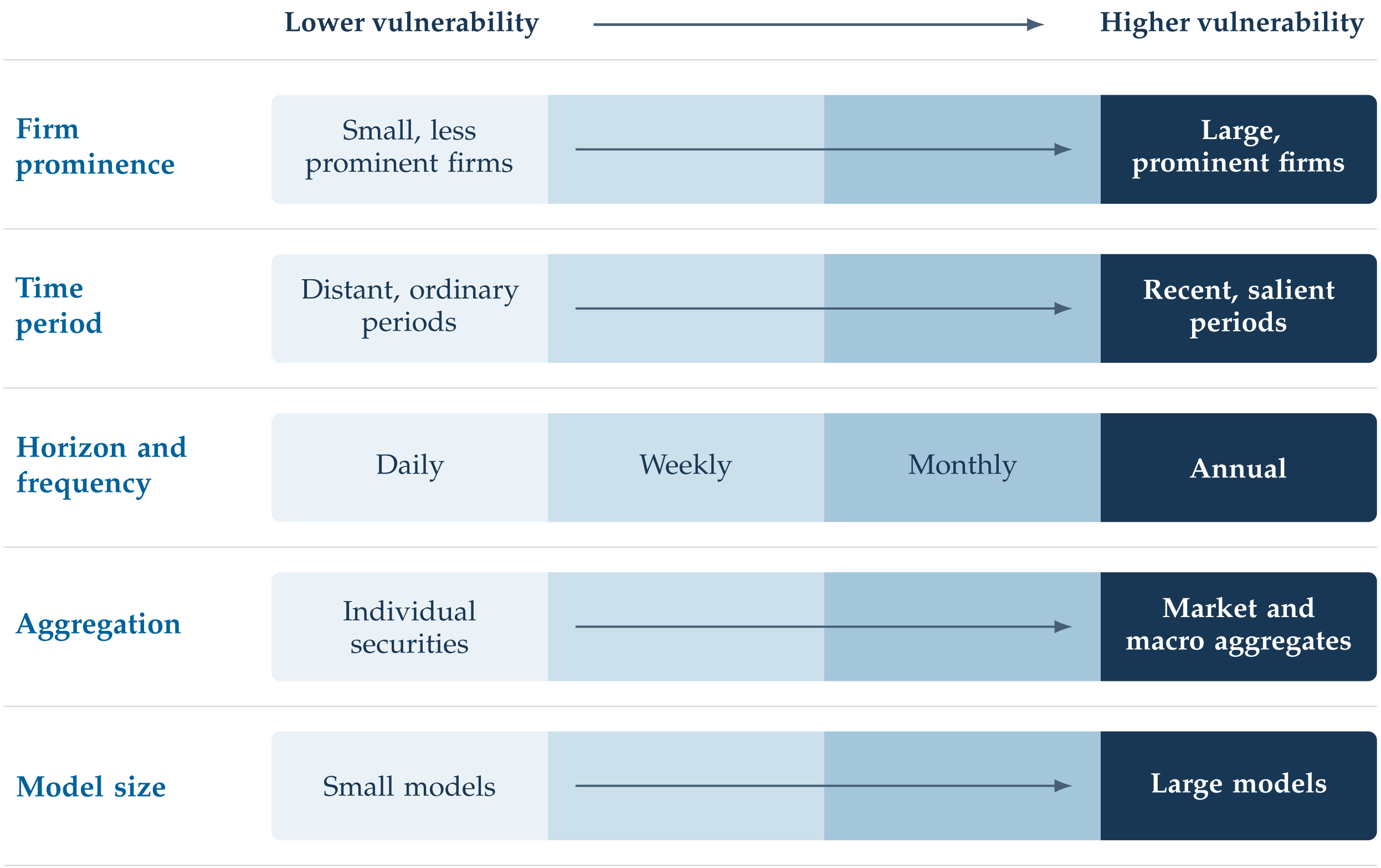

Figure~\ref{fig:lab_vulnerability} summarizes the current understanding of how lookahead bias varies across research settings based on the research cited above \citep{crane2025total, didisheim_ais_2025, engelberg_entity_2025, lopez-lira_memorization_2025}. Lookahead bias is more severe for information about large firms or market and macroeconomic aggregates, at long forecast horizons, during recent or salient periods, and for large models (Table~\ref{tab:recall_accuracy}). These patterns help reconcile the modest bias found in daily firm-level news applications such as \cite{engelberg_entity_2025} and \cite{he_chronologically_2025} with the severe bias found in settings like \cite{lopez-lira_memorization_2025}. These are empirical patterns rather than guarantees: settings at the opposite end of each dimension, such as small firms, less prominent periods, daily or shorter horizons, individual securities, and small models, likely reduce exposure to lookahead bias but do not preclude it.

\section{Practical Guidance}

Entity neutering and chronologically consistent models offer distinct advantages, and which one to choose depends on whether the task requires a frontier model. Entity neutering retains frontier capability at the cost of having to correctly specify the channels of lookahead bias, while chronologically consistent models guarantee temporal consistency at the cost of model capability. This section provides guidance on this choice. 

\textbf{Changing the text} via entity neutering is best when researchers need state-of-the-art LLMs and can specify the channels through which lookahead bias may arise. Modern frontier models have capabilities that smaller chronologically consistent models cannot match. For tasks requiring subtle language comprehension, nuanced sentiment extraction, or complex reasoning, entity neutering allows researchers to use the best available models while addressing lookahead bias. 

\textbf{Changing the model} via chronologically consistent language models provides the strongest guarantee against lookahead bias without pre-specifying channels through which it operates. ChronoBERT and ChronoGPT are the solution when temporal consistency is essential but frontier-model capability is not. These models are also practical for large-scale applications: their modest size makes them feasible for embedding millions of documents, where massive models would be prohibitively expensive. In addition, these models can be fine-tuned further for specific applications.

\usetikzlibrary{arrows.meta,calc,backgrounds,shapes.geometric}
\definecolor{UCSDnavy}{RGB}{24,55,84}
\definecolor{UCSDblue}{RGB}{0,98,155}
\definecolor{UCSDgold}{RGB}{182,145,0}
\definecolor{UCSDpurple}{RGB}{99,84,150}
\colorlet{chronofill}{UCSDblue!16}
\colorlet{neuterfill}{UCSDgold!20}
\colorlet{sharedfill}{UCSDpurple!16}
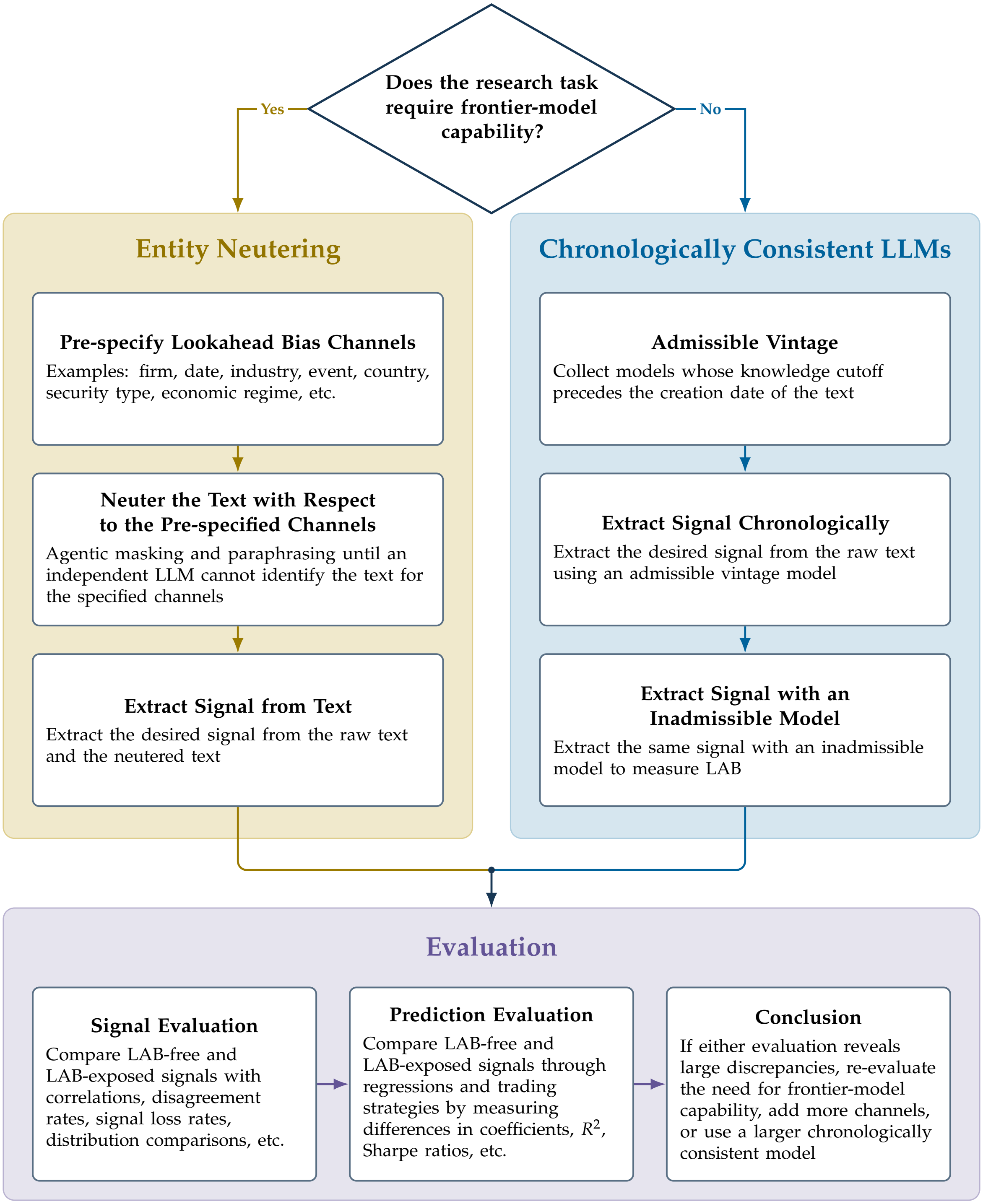
\begin{figure}[H]
\centering
\normalfont\normalsize\linespread{1}\selectfont
\hyphenpenalty=10000 \exhyphenpenalty=10000 \tolerance=9999
\begin{tikzpicture}[
  x=1cm,y=1cm,
  font=\fontsize{9}{11}\selectfont,
  >={Latex[length=2.4mm,width=1.8mm]},
  decision/.style={
    diamond,
    draw=UCSDnavy,
    fill=white,
    line width=1pt,
    aspect=1.75,
    align=center,
    text width=3.60cm,
    inner sep=1.5pt,
    font=\fontsize{9}{11}\selectfont\bfseries
  },
  method/.style={
    draw=UCSDnavy!72,
    fill=white,
    line width=0.75pt,
    rounded corners=3pt,
    align=center,
    anchor=north,
    text width=6.05cm,
    minimum height=2.40cm,
    inner sep=6pt
  },
  evalbox/.style={method,text width=4.05cm,minimum height=3.05cm},
  body/.style={font=\fontsize{8}{9.6}\selectfont},
  flow/.style={-{Latex[length=2.4mm]},line width=0.9pt,color=UCSDnavy},
  blueline/.style={flow,color=UCSDblue},
  goldline/.style={flow,color=UCSDgold!85!black},
  purpleline/.style={flow,color=UCSDpurple},
  feeder/.style={line width=0.9pt,rounded corners=4pt},
  lanetitle/.style={font=\fontsize{12}{14}\selectfont\bfseries,anchor=center},
  edgelabel/.style={
    font=\fontsize{7}{8.4}\selectfont\bfseries,fill=white,inner sep=1.5pt}
]
\begin{scope}[on background layer]
  \fill[neuterfill,rounded corners=5pt] (0.20,6.51) rectangle (7.60,16.37);
  \draw[UCSDgold!45,line width=0.55pt,rounded corners=5pt]
    (0.20,6.51) rectangle (7.60,16.37);
  \fill[chronofill,rounded corners=5pt] (8.20,6.51) rectangle (15.60,16.37);
  \draw[UCSDblue!32,line width=0.55pt,rounded corners=5pt]
    (8.20,6.51) rectangle (15.60,16.37);
  \fill[sharedfill,rounded corners=5pt] (0.20,0.80) rectangle (15.60,5.41);
  \draw[UCSDpurple!45,line width=0.55pt,rounded corners=5pt]
    (0.20,0.80) rectangle (15.60,5.41);
\end{scope}
\node[decision] (frontier) at (7.90,18.02) {
  Does the research task require frontier-model capability?
};
\draw[goldline] (frontier.west) -- node[edgelabel,pos=0.5] {Yes} (3.90,18.02)
  -- (3.90,16.37);
\draw[blueline] (frontier.east) -- node[edgelabel,pos=0.5] {No} (11.90,18.02)
  -- (11.90,16.37);
\node[lanetitle,text=UCSDgold!80!black] at (3.90,15.77) {Entity Neutering};
\node[method] (e1) at (3.90,15.13) {
  \textbf{Pre-specify Lookahead Bias Channels}\par\vspace{3pt}%
  \leftskip0pt\rightskip0pt\parfillskip0pt plus1fil\parindent0pt
  {\fontsize{8}{9.6}\selectfont Examples: firm, date, industry, event, country, security type, economic regime, etc.\par}
};
\node[method] (e2) at (3.90,12.28) {
  \textbf{Neuter the Text with Respect to the Pre-specified Channels}\par\vspace{3pt}%
  \leftskip0pt\rightskip0pt\parfillskip0pt plus1fil\parindent0pt
  {\fontsize{8}{9.6}\selectfont Agentic masking and paraphrasing until an independent LLM cannot identify the text for the specified channels\par}
};
\node[method] (e3) at (3.90,9.43) {
  \textbf{Extract Signal from Text}\par\vspace{3pt}%
  \leftskip0pt\rightskip0pt\parfillskip0pt plus1fil\parindent0pt
  {\fontsize{8}{9.6}\selectfont Extract the desired signal from the raw text and the neutered text\par}
};
\draw[goldline] (e1) -- (e2);
\draw[goldline] (e2) -- (e3);
\node[lanetitle,text=UCSDblue] at (11.90,15.77) {Chronologically Consistent LLMs};
\node[method] (c1) at (11.90,15.13) {
  \textbf{Admissible Vintage}\par\vspace{3pt}%
  \leftskip0pt\rightskip0pt\parfillskip0pt plus1fil\parindent0pt
  {\fontsize{8}{9.6}\selectfont Collect models whose knowledge cutoff precedes the creation date of the text\par}
};
\node[method] (c2) at (11.90,12.28) {
  \textbf{Extract Signal Chronologically}\par\vspace{3pt}%
  \leftskip0pt\rightskip0pt\parfillskip0pt plus1fil\parindent0pt
  {\fontsize{8}{9.6}\selectfont Extract the desired signal from the raw text using an admissible vintage model\par}
};
\node[method] (c3) at (11.90,9.43) {
  \textbf{Extract Signal with an Inadmissible Model}\par\vspace{3pt}%
  \leftskip0pt\rightskip0pt\parfillskip0pt plus1fil\parindent0pt
  {\fontsize{8}{9.6}\selectfont Extract the same signal with an inadmissible model to measure LAB\par}
};
\draw[blueline] (c1) -- (c2);
\draw[blueline] (c2) -- (c3);
\draw[feeder,color=UCSDgold!85!black]
  (e3.south) -- (3.90,6.01) -- (7.90,6.01);
\draw[feeder,color=UCSDblue]
  (c3.south) -- (11.90,6.01) -- (7.90,6.01);
\fill[UCSDnavy] (7.90,6.01) circle (1.5pt);
\node[lanetitle,text=UCSDpurple] at (7.90,4.81) {Evaluation};
\node[evalbox] (p1) at (2.90,4.17) {
  \textbf{Signal Evaluation}\par\vspace{3pt}%
  \leftskip0pt\rightskip0pt\parfillskip0pt plus1fil\parindent0pt
  {\fontsize{8}{9.6}\selectfont Compare LAB-free and LAB-exposed signals with correlations, disagreement rates, signal loss rates, distribution comparisons, etc.\par}
};
\node[evalbox] (p2) at (7.90,4.17) {
  \textbf{Prediction Evaluation}\par\vspace{3pt}%
  \leftskip0pt\rightskip0pt\parfillskip0pt plus1fil\parindent0pt
  {\fontsize{8}{9.6}\selectfont Compare LAB-free and LAB-exposed signals through regressions and trading strategies by measuring differences in coefficients, $R^2$, Sharpe ratios, etc.\par}
};
\node[evalbox] (p3) at (12.90,4.17) {
  \textbf{Conclusion}\par\vspace{3pt}%
  \leftskip0pt\rightskip0pt\parfillskip0pt plus1fil\parindent0pt
  {\fontsize{8}{9.6}\selectfont If either evaluation reveals large discrepancies, re-evaluate the need for frontier-model capability, add more channels, or use a larger chronologically consistent model\par}
};
\draw[purpleline] (p1) -- (p2);
\draw[purpleline] (p2) -- (p3);
\draw[flow] (7.90,6.01) -- (7.90,5.41);
\end{tikzpicture}
\caption{A workflow for addressing lookahead bias (`LAB').}
\label{fig:flowchart}
\end{figure}

Figure \ref{fig:flowchart} traces the procedures, which follow \cite{engelberg_entity_2025} and \cite{he_chronologically_2025}, respectively. Tasks that are complicated, multi-stage, or text-intensive may require frontier models. In that case, entity neutering is the natural choice, but it requires the researcher to assume a certain set of channels for lookahead bias. However, for tasks that simpler models can perform, chronologically consistent LLMs provide an option that guarantees no lookahead bias and does not require channels to be pre-specified. 

Whichever method is applied, the researcher should first document how lookahead bias affects the extracted signal, comparing the signal from raw text with that from neutered text or, under chronological consistency, the signal from the admissible model with that from an inadmissible one. Pearson correlations, disagreement rates, distribution comparisons, and subsample decompositions all convey how far the signal has changed.

A second evaluation traces these changes into downstream predictions and coefficients. \cite{engelberg_entity_2025} predict firm returns at $t+1$ from sentiment in firm news at $t$; under the assumption that the channels for lookahead bias are firm and date, the performance gap between raw and neutered text, measured by loss or by portfolio returns, bounds the share of the raw signal's performance attributable to lookahead bias. The admissible versus inadmissible comparison is analogous; any differences may reflect either lookahead bias or differences in model capabilities. Researchers should also report whether coefficients shift significantly and whether the gap varies over time or concentrates in particular groups of observations, akin to the analysis done in Section~\ref{sec:greatest_LAB}. 

Large discrepancies call for revisiting the design. Under chronological consistency, a wide gap may reflect lookahead bias or simply the greater capability of the inadmissible model. When the gap is wide and performance is poor, the researcher can turn to larger chronologically consistent models or to entity neutering. Under entity neutering, the gap may instead reflect information destroyed by masking and paraphrasing. Researchers can verify this by benchmarking against chronologically consistent models and then modify the algorithm to preserve more information while still closing the chosen lookahead bias channels. A new identification-threatening channel calls for repeating the entity neutering procedure with that channel added in the first step of Figure \ref{fig:flowchart}. Large and significant gaps in predictive ability within a particular group of observations point to such a channel.

Auditing external research with LLMs requires care. The audit must first establish when the text was generated and when the model's training corpus ends. A cutoff before the text generation date leaves the model chronologically consistent and limits lookahead bias. A cutoff after that date requires further safeguards such as entity neutering. Either case still demands evidence on signal degradation and forecast performance with the statistics and methods mentioned above. With entity neutering in particular, researchers should state and defend their choice of lookahead bias channels.

\section{Conclusion}

Lookahead bias threatens the validity of language-model-based financial research. Models trained on recent data may ``know'' outcomes that were unknown at the time, inflating the apparent predictive power of text-based strategies.

This paper surveys two complementary strategies for addressing the problem. Changing the text via entity neutering anonymizes inputs so that model outputs are not contaminated by future knowledge. Changing the model via chronologically consistent language models---both pretrained and instruction-tuned---ensures models see only data available at each historical moment.

Results from both strategies suggest that lookahead bias in daily news-based return prediction appears modest. The strong predictability documented in this recent research largely survives when researchers eliminate or control for lookahead bias. That said, these results apply to a specific setting. The scope for lookahead bias is likely greater for large, prominent firms, more recent or salient periods, annual horizons, market and macroeconomic aggregates, and larger models. We provide practical guidance to researchers and practitioners about how and when to apply the approaches surveyed here.

All models and code are publicly available. ChronoBERT, ChronoGPT, and ChronoGPT-Instruct are hosted on Hugging Face at \url{https://huggingface.co/manelalab}. Entity neutering code is available on GitHub at \url{https://github.com/LukaVuli/Entity_Neutering}. We hope these tools enable robust language-model applications across finance and the broader social sciences.

\section*{Disclosure statement}
After the paper's initial submission, Asaf Manela and Jimmy Wu began consulting for a firm that develops chronologically consistent LLMs. 
The authors declare no other competing financial interests or personal relationships that could have appeared to influence the work reported in this paper.

\newpage
\bibliographystyle{apalike}
\bibliography{References}

\clearpage
\appendix 
\section*{Appendix}

\section{Running Example}
\captionof{exhibit}{Raw news article about Chipotle Mexican Grill}
\label{ex:chipotle}
\begin{quote}
    Chipotle: What Investors Should Expect from New Management -- Barrons.com By David Marino-Nachison 

    It looks like Chipotle Mexican Grill's new CEO is already shaking things up. So what should investors expect? We'll see -- but for now, investors are still enjoying the bump the company's shares have enjoyed since Brian Niccol was named to the job in mid-February. Earlier this week, the Barron's Next 50 company reported that CMO Mark Crumpacker was leaving after almost a decade. It's not shocking that a new CEO would make changes in upper management, of course, and in a Wednesday note Maxim Group said more are likely. Niccol, the analysts wrote, ``is moving quickly to take action and make his presence known,'' and more departures, imports from Yum Brands (YUM) -- Niccol's previous employer -- and the creation of new executive positions, perhaps including one for international franchise development, could follow. Niccol may choose to make same-store sales growth, rather than boosting profit margins, Guggenheim analysts wrote recently; given that the brand has been beset by issues that have helped keep people away, that's logical. ``In an era of heightened competition the Chipotle (CMG) brand requires a much greater external focus, which Mr. Niccol appears to offer along with a broader knowledge base of how to approach both menu innovation and operational improvements,'' they wrote. An increased focus on digital sales -- important to the takeout-heavy company -- and, perhaps, delivery, as well as menu changes and increased marketing, could be on the way, wrote Guggenheim. As for the shares, Wells Fargo wrote earlier this month, investors should be patient. ``We see little near-term opportunity for CMG's new leadership to pull top or bottom line levers that could fully merit the stock's current valuation premium,'' they wrote, citing four principal reasons. (The section below has been lightly copy-edited for clarity.) ``Chipotle's current and future efforts to reignite [same-store sales] growth are not occurring in a vacuum, with many fast casual peers aggressively pursuing similar top-line strategies; the Chipotle business model -- particularly the linear production line -- limits the potential impact from aggressive pivots in both new product and limited-time only product intros; overdue investments in operational capability and the customer experience will limit cost control opportunities; and increased leverage-driven share repurchase could be minimally accretive.''
\end{quote}

\captionof{exhibit}{Entity-neutered news article about Chipotle Mexican Grill}
\label{ex:chipotle_neutered}
\begin{quote}
    Org\_1: Investor Outlook After Leadership Change --- Link\_1 By Person\_1
    
    It seems Org\_1's new chief executive is already making waves. So what should stakeholders anticipate? Time will tell, but for now, holders have benefited from a rise in Ticker\_1 after Person\_2 assumed the role on Date\_1. Earlier this week, Org\_1 announced that Person\_3 would depart after Date\_4. Predictably, a fresh leader tends to reshape the upper ranks, and in Date\_3 remarks, Org\_3 analysts suggested additional departures may follow. Person\_2 is described by Org\_3 as moving quickly to act and establish a visible presence, with further exits, moves from Org\_4 (Ticker\_2) --- Person\_2's prior employer --- and the creation of new senior roles, perhaps including one dedicated to Prod\_line\_1 development, on the horizon. Person\_2 might focus on growing existing-location sales rather than widening margins, Org\_3 analysts wrote lately. Given that the Org\_1 entity has faced headwinds that deter customers, this path makes sense. ``In a highly competitive setting, Org\_1 benefits from stronger external focus, which Person\_2 seems to provide, along with a broader understanding of how to handle Prod\_type\_1 and operational enhancements,'' they stated. A greater emphasis on Prod\_type\_1 --- relevant to the off-premises-focused Org\_1 --- along with potential improvements in Service\_1, Prod\_line\_1 changes, and stronger marketing, could be forthcoming, according to Org\_3 analysts. On the stock, Person\_4 noted earlier Date\_2 that investors ought to be patient. ``We see limited near-term opportunities for Ticker\_1's new leadership to move revenue or earnings levers that would fully justify Ticker\_1's current valuation premium,'' they stated, citing Metric\_1 as a primary rationale. (The following section has been lightly revised for clarity.) ``Ticker\_1's present and planned efforts to spur growth in existing-location sales are not happening in isolation, with many peer firms pursuing similar revenue strategies; the Ticker\_1 brand --- especially the main production line --- reduces the potential impact from aggressive changes in both new offerings and Prod\_line\_1 introductions; overdue investments in operational capability and customer experience will limit opportunities for cost containment; and debt-fueled buybacks could yield only modest benefits.''
\end{quote}

\end{document}